\documentclass[conference]{IEEEtran}
\usepackage{cite}
\usepackage{amsmath,amssymb}
\usepackage{graphicx}
\usepackage{booktabs,tabularx,array}
\usepackage{tikz}
\usetikzlibrary{arrows.meta,positioning,fit,calc}
\usepackage{url}
\usepackage[hidelinks]{hyperref}
\newcolumntype{Y}{>{\raggedright\arraybackslash}X}
\newcommand{\R}{\mathbb{R}}
\hypersetup{pdftitle={YMiRNet: Multimodal Transfer Learning for Data-Scarce miRNA-Protein Interaction Prediction},pdfauthor={Sasan Azizian, Elham Rastegari, Juan Cui}}

\begin{document}
\title{YMiRNet: Multimodal Transfer Learning for Data-Scarce miRNA--Protein Interaction Prediction}
\author{\IEEEauthorblockN{Sasan Azizian}\IEEEauthorblockA{\small\textit{College of Science and Technology}\\\textit{Bellevue University}\\Bellevue, Nebraska, USA\\\href{mailto:sazizian@bellevue.edu}{\nolinkurl{sazizian@bellevue.edu}}\\\footnotesize ORCID: \href{https://orcid.org/0009-0004-3865-5798}{0009-0004-3865-5798}}\and\IEEEauthorblockN{Elham Rastegari}\IEEEauthorblockA{\small\textit{Business Intelligence \& Analytics}\\\textit{Creighton University}\\Omaha, Nebraska, USA\\\href{mailto:elhamrastegari@creighton.edu}{\nolinkurl{elhamrastegari@creighton.edu}}\\\footnotesize ORCID: \href{https://orcid.org/0000-0002-6722-627X}{0000-0002-6722-627X}}\and\IEEEauthorblockN{Juan Cui}\IEEEauthorblockA{\small\textit{School of Computing}\\\textit{University of Nebraska--Lincoln}\\Lincoln, Nebraska, USA\\\href{mailto:jcui@unl.edu}{\nolinkurl{jcui@unl.edu}}\\\footnotesize ORCID: \href{https://orcid.org/0000-0001-6581-6850}{0000-0001-6581-6850}}}
\maketitle

\begin{abstract}
Experimentally supported microRNA (miRNA)--protein interactions are limited and unevenly distributed across proteins, motivating transfer from larger RNA-binding resources. We present YMiRNet, a supervised multimodal scoring framework that integrates RNA/miRNA nucleotide sequences, protein evolutionary profiles, and protein contact maps. Dedicated encoders feed an attention-guided fusion module and a binary prediction head. The same three-branch architecture is first pretrained on RNA--RNA-binding protein examples and then adapted to a smaller miRNA-associated resource. This scoring formulation complements the candidate discovery and similarity analysis workflow of DeepMiRBP. On the inherited target benchmark, YMiRNet achieves accuracy of 0.862, F1 of 0.868, and ROC-AUC of 0.879. Within-model ablations show absolute ROC-AUC differences of 0.009 for source pretraining, 0.015 for the full input set relative to sequence alone, and 0.004 for attention fusion relative to concatenation. These descriptive results support further investigation of transfer and complementary protein features under limited target supervision. We distinguish held-out-example classification from candidate discovery and identify the provenance, uncertainty, and entity-disjoint evaluations needed to assess broader biological use.
\end{abstract}


\section{Introduction}
MicroRNAs (miRNAs) regulate gene expression through post-transcriptional mechanisms that influence RNA stability, translation, and target recognition~\cite{bartel2004micrornas,filipowicz2008mechanisms,bartel2009micrornas}. Their regulatory effects also connect miRNA activity to disease, including cancer~\cite{iorio2009micrornas}. Understanding how proteins recognize and transport these short RNAs is therefore relevant to both molecular regulation and computational hypothesis generation.

Beyond intracellular regulation, extracellular vesicles can carry miRNAs between cells. Exosome-mediated RNA transfer and miRNA-loaded vesicle transfer from T cells illustrate this communication role~\cite{valadi2007exosome,mittelbrunn2011unidirectional}. Loading is selective: hnRNPA2B1 recognizes sorting-associated motifs, nucleotide additions distinguish cellular and exosomal small-RNA populations, and sequence codes influence vesicle release and cellular retention~\cite{villarroya2013sumoylated,koppers2014nontemplated,garcia2022microrna}. Reviews of RNA loading and studies of distinct vesicle subtypes further show that sorting involves multiple mechanisms and cellular contexts~\cite{janas2015mechanisms,temoche2019distinct}. These findings motivate protein-aware analysis; they do not make every predicted association evidence of a sorting mechanism.

Data scarcity complicates this analysis. Experimentally characterized binding resources can provide extensive supervision for general RNA--RBP recognition~\cite{vanNostrand2020largeScale}, while miRNA-associated labels remain more limited. The source and target settings also differ in sequence length, assay context, and protein coverage. Transfer learning offers a way to initialize a small-target model from broader RNA-binding supervision, provided evaluation distinguishes reusable binding information from repeated entities or correlated examples.

DeepMiRBP introduced a hybrid workflow for discovering candidate miRNA-binding proteins~\cite{azizian2024deepmirbp}. It transfers sequence representations from RNA-binding data to the miRNA domain, uses cosine similarity to prioritize candidates, and explores related proteins using evolutionary and structural representations. The associated doctoral work documents this sequence transfer and protein feature lineage~\cite{azizian2024dissertation}. DeepMiRBP also reports classification metrics for its learning components; its complete discovery workflow has a broader endpoint than those classifiers.

YMiRNet studies supervised scoring of an explicitly supplied RNA/miRNA--protein example. The model integrates nucleotide sequence, position-specific scoring matrix (PSSM), and protein contact map information into a single trainable scoring architecture. The same three branches are used during source-domain pretraining and target-domain adaptation. This formulation enables examination of source initialization, protein modalities, and fusion strategy within the model. Table~\ref{tab:scope} defines its relationship to DeepMiRBP without treating the two workflows as interchangeable evaluation targets.

This study makes three contributions: (1) a three-branch pretrain--adapt formulation for supervised miRNA-associated scoring; (2) an analysis of transfer, input modalities, and attention fusion using the inherited resource design; and (3) a task-specific interpretation of the classification results that separates benchmark discrimination from candidate discovery and physical-binding validation.

\section{Related Work and Task Scope}
\subsection{RNA--Protein Representation Learning}
DeepBind demonstrated learning of sequence-binding preferences with convolutional networks, and GraphProt modeled RNA sequences and structures using graph representations~\cite{alipanahi2015predicting,maticzka2014graphprot}. DeeperBind added recurrent modeling for DNA-binding specificity~\cite{hassanzadeh2016deeperbind}. In RNA-specific modeling, cross-domain integration, distributed sequence representations, local/global convolutional features, and convolutional--recurrent sequence/structure modeling provide complementary approaches~\cite{pan2017rna,pan2018learning,pan2018predicting,pan2018prediction}. Contextual amino-acid modeling has also been studied for DNA-binding protein classification~\cite{hu2019improved}. That protein-level task is methodologically related but is distinct from predicting which RNA associates with a specified protein.

Modern alternatives include BERT-RBP for RBP-binding prediction, RNA-FM for pretrained RNA representations, and the protein language-model representations underlying ESM-based structure prediction~\cite{yamada2022bertRBP,chen2022rnafm,lin2023esm2}. These approaches offer possible replacements for particular encoders. They have not been evaluated under the target protocol used here, so their predictive quality and cost relative to YMiRNet remain open empirical questions.

Multi-encoder fusion also has architectural precedents outside molecular prediction. Y-Map and a related neural-symbolic ORM design study combine learned schema representations with structural descriptors~\cite{azizian2026ymap,azizian2026neuralorm}; TriORM integrates schema, workload, and static-cost representations for performance estimation~\cite{azizian2026triorm}. These studies informed the use of separate encoders followed by learned fusion in YMiRNet. Their database tasks provide design context, while biological evaluation depends on the RNA--RBP and miRNA-associated resources examined here.

\subsection{Complementary Roles of DeepMiRBP and YMiRNet}
DeepMiRBP prioritizes protein candidates for a query miRNA and supports similarity-based exploration of related proteins. YMiRNet conditions a supervised score on both the input sequence and the features of a specified protein. A future screening application would therefore need protein features for every scored candidate and a separate assessment of ranking quality. Table~\ref{tab:scope} summarizes the computational roles.

\begin{table}[t]
\caption{Computational roles and evidence scope. The formulations support different evaluation questions.}
\label{tab:scope}
\centering\footnotesize
\begin{tabularx}{\columnwidth}{@{}p{0.18\columnwidth}YY@{}}
\toprule
Aspect & DeepMiRBP & YMiRNet \\
\midrule
Primary use & Candidate discovery and similarity-based prioritization & Supervised scoring of a supplied RNA/miRNA--protein example \\
Protein evidence & Evolutionary and structural representations support protein-similarity refinement & Evolutionary and structural representations enter the trainable classifier \\
Final output & Ranked candidates and protein-similarity information & Sigmoid score for the supplied example \\
Evidence reported & Component classification metrics and discovery-oriented case studies & Classification point estimates and within-model ablations \\
Validation needed & Experimental follow-up of candidate associations & Entity-disjoint testing, calibration, and experimental follow-up \\
\bottomrule
\end{tabularx}
\end{table}

Classification accuracy, a cosine-similarity score, and recovery of a biologically supported candidate are distinct quantities. An improvement in one does not imply an improvement in the others. In particular, component-level classification results from DeepMiRBP do not capture the full scope of its ranking-and-refinement workflow. We therefore use the journal study to explain provenance and task scope, rather than to construct a retrospective performance ranking between the two systems.

\section{Data and Input Representation}
\label{sec:data}
\subsection{Resource Provenance and Dataset Scale}
The experiments follow the source- and target-domain resource design described in DeepMiRBP~\cite{azizian2024deepmirbp}. That resource draws on RNA-binding-site collections associated with RBPSuite and iDeepS, alongside miRNA-related resources and AGO-associated CLASH evidence~\cite{rbpsuite2020,pan2018prediction,helwak2013mapping}. CLASH detects RNA interactions associated with an AGO context; such evidence must not be treated as a comprehensive experimental map of direct physical binding between arbitrary miRNAs and proteins.

Table~\ref{tab:data} lists the inherited split counts. The source resource contains 18,380,117 labeled examples, including 8,822,297 positives and 9,557,820 negatives. The target resource contains 36,071 labeled examples, including 18,515 positives and 17,556 negatives. Training counts in the table precede the validation holdout. The smaller target resource motivates transfer; example totals do not measure protein-family coverage or independent biological interactions.

\begin{table}[t]
\caption{Inherited source and target split counts. Counts describe labeled examples, not unique entities or independently validated pairs.}
\label{tab:data}
\centering\footnotesize
\begin{tabular}{@{}llrr@{}}
\toprule
Domain & Split & Positive & Negative \\
\midrule
RNA--RBP & Training & 7,940,067 & 8,602,038 \\
RNA--RBP & Test & 882,230 & 955,782 \\
miRNA-associated & Training & 16,665 & 15,801 \\
miRNA-associated & Test & 1,850 & 1,755 \\
\bottomrule
\end{tabular}
\end{table}

The target positives sum to the 18,515 examples associated with the AGO-related resource in DeepMiRBP. The journal also describes a larger EVPsort collection; the split totals do not show that every EVPsort interaction became a target training pair. The target findings are consequently interpreted within the context of the inherited miRNA-associated setting. A record-level mapping from each target sequence to its protein accession, evidence source, and label is required before extending these findings to general pairwise miRNA--protein prediction.

\subsection{Source Binding Regions and Negative Labels}
The inherited source preprocessing merges RBP binding peaks, intersects them with reference gene regions using BEDTools, and extends short overlapping positive regions upstream and downstream~\cite{azizian2024deepmirbp,bedtools2010}. Negative windows of 101 nucleotides are generated with \texttt{shuffleBed}; sequence extraction uses \texttt{fastaFromBed}. The original resource retains up to 60,000 positives and 60,000 negatives per RBP when more examples are available. The prior preprocessing describes a 101-nucleotide window design, but the exact handling of longer positive peaks is unspecified. Peak consolidation does not demonstrate that all resulting windows are nonoverlapping or independent.

The source negatives represent benchmark background regions rather than exhaustive experimental evidence of non-binding. The exact target-negative construction and its sequence-to-protein assignment are not sufficiently documented to classify every negative as a verified non-interaction or as a randomly sampled unsupported pair. We therefore refer to the negatives from both domains as benchmark negative labels. Their possible contamination by unobserved binding events limits biological interpretation of specificity and precision.

\subsection{Sequence, Evolutionary, and Structural Inputs}
For an input sequence $r$ with $L$ biological nucleotide positions, the sequence branch uses learned nucleotide embeddings. The inherited sequence representation describes a length-101 input design and zero padding for shorter miRNAs~\cite{azizian2024deepmirbp}. Attention aggregation is defined over the biological positions; padding must be excluded from this aggregation in an implementation. The exact token handling and padding-mask implementation are among the details needed for complete reproduction.

For a protein with $P$ residues, its PSSM provides a $P\times20$ evolutionary profile. PSSMs summarize position-specific residue preferences from sequence-search information; PSI-BLAST provides iterative profile construction, and UniProt is a standard protein sequence and accession resource~\cite{altschul1997gapped,uniprot2017universal}. The cited resources do not identify the exact database release used for the present features. The protein-side resource described in DeepMiRBP includes predicted structural/contact information from AlphaFold-related resources and ResPRE~\cite{azizian2024deepmirbp,alphafold2021,respre2019}. Coordinate-derived contacts and predicted contact scores are different representations and require explicit provenance when combined.

For coordinate-derived features, YMiRNet specifies the binary contact rule $C_{ij}=\mathbb{1}[\lVert\mathbf{x}_i-\mathbf{x}_j\rVert_2<8\,\text{\AA}]$, where $\mathbf{x}_i$ is residue $i$'s C$_\alpha$ coordinate. The 8-\AA{} cutoff is a geometric choice within the 6--8-\AA{} range discussed in DeepMiRBP; this study does not provide a cutoff-sensitivity experiment to establish its optimality. A predicted contact-probability matrix cannot be interpreted as a C$_\alpha$ distance matrix without an additional conversion rule.

PSSM and contact-map inputs are vectorized for the protein encoders. Exact input widths, residue ordering, length normalization, truncation, missing-residue handling, and the selection rule among alternative protein structures are not specified sufficiently for independent reconstruction. These omissions are relevant because fixed-width dense layers require a consistent mapping from variable-length proteins. No particular padding, resizing, structure-selection, or homology-filtering procedure is assumed in interpreting the results.

\subsection{Split Interpretation}
The inherited training and test partitions define the evaluation setting. A stratified 10\% subset of each training partition is used for validation; the predefined test partition is reserved for final evaluation. This design is a held-out-example evaluation. It does not guarantee that test proteins, miRNAs, homologous sequences, or overlapping genomic windows are absent from training.

The numbers of unique entities, the intersections between training and test entities, the thresholds for sequence identity, and the ty, and duplicate checks across domains are not reported. We therefore do not call this a leakage-free benchmark or infer cold-protein, cold-miRNA, or double-cold generalization from it.

\section{YMiRNet Formulation}
\label{sec:method}
\subsection{Supervised Multimodal Scoring}
YMiRNet uses a three-branch architecture to learn from RNA sequence, protein evolutionary profiles, and protein contact maps. A common fusion module and binary scoring head connect these representations to the interaction-label objective.

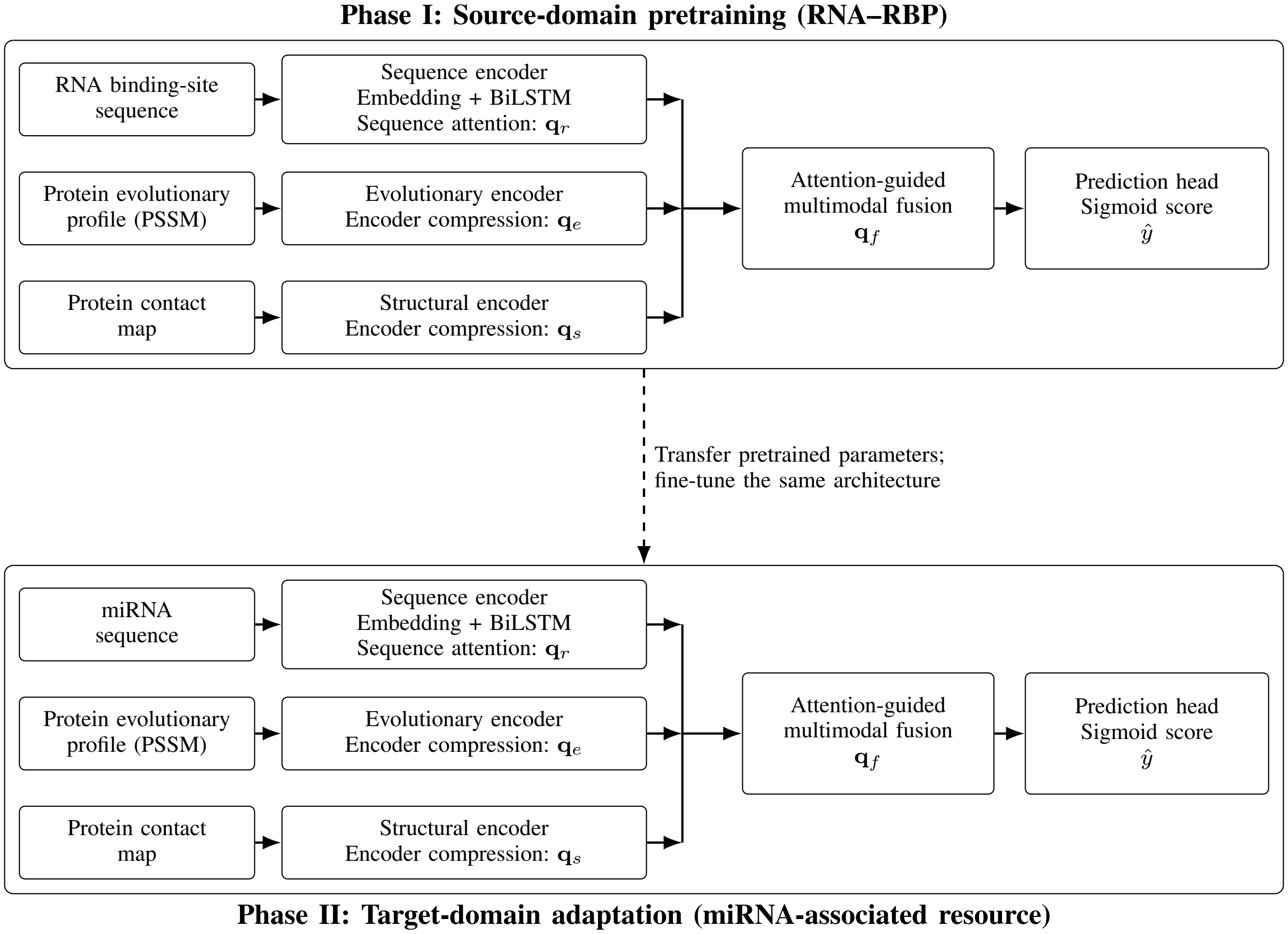
\begin{figure*}[t]
\centering
\begin{tikzpicture}[font=\footnotesize,>=Latex,box/.style={draw,rounded corners=2pt,align=center,minimum height=9mm,inner sep=3pt},input/.style={box,text width=27mm},enc/.style={box,text width=43mm},fusion/.style={box,text width=29mm,minimum height=15mm},output/.style={box,text width=28mm,minimum height=15mm},panel/.style={draw,rounded corners=3pt,inner sep=5pt},arr/.style={->,thick}]
\node[input] (s_seq) at (0,1.35) {RNA binding-site\\sequence};
\node[input] (s_pssm) at (0,0) {Protein evolutionary\\profile (PSSM)};
\node[input] (s_contact) at (0,-1.35) {Protein contact\\map};
\node[enc] (s_seqenc) at (4.05,1.35) {Sequence encoder\\Embedding + BiLSTM\\Sequence attention: $\mathbf q_r$};
\node[enc] (s_evoenc) at (4.05,0) {Evolutionary encoder\\Encoder compression: $\mathbf q_e$};
\node[enc] (s_strenc) at (4.05,-1.35) {Structural encoder\\Encoder compression: $\mathbf q_s$};
\coordinate (s_merge_top) at (6.75,1.35);
\coordinate (s_merge_mid) at (6.75,0);
\coordinate (s_merge_bot) at (6.75,-1.35);
\draw[thick] (s_merge_top)--(s_merge_bot);
\node[fusion] (s_fusion) at (9.05,0) {Attention-guided\\multimodal fusion\\$\mathbf q_f$};
\node[output] (s_out) at (12.5,0) {Prediction head\\Sigmoid score\\$\hat y$};
\foreach \a/\b in {s_seq/s_seqenc,s_pssm/s_evoenc,s_contact/s_strenc}{\draw[arr] (\a.east)--(\b.west);}
\draw[arr] (s_seqenc.east)--(s_merge_top);
\draw[arr] (s_evoenc.east)--(s_merge_mid);
\draw[arr] (s_strenc.east)--(s_merge_bot);
\draw[arr] (s_merge_mid)--(s_fusion.west);
\draw[arr] (s_fusion.east)--(s_out.west);
\node[panel,fit=(s_seq)(s_pssm)(s_contact)(s_seqenc)(s_evoenc)(s_strenc)(s_fusion)(s_out),label={[font=\bfseries]above:Phase I: Source-domain pretraining (RNA--RBP)}] (sourcepanel) {};
\begin{scope}[yshift=-6.5cm]
\node[input] (t_seq) at (0,1.35) {miRNA\\sequence};
\node[input] (t_pssm) at (0,0) {Protein evolutionary\\profile (PSSM)};
\node[input] (t_contact) at (0,-1.35) {Protein contact\\map};
\node[enc] (t_seqenc) at (4.05,1.35) {Sequence encoder\\Embedding + BiLSTM\\Sequence attention: $\mathbf q_r$};
\node[enc] (t_evoenc) at (4.05,0) {Evolutionary encoder\\Encoder compression: $\mathbf q_e$};
\node[enc] (t_strenc) at (4.05,-1.35) {Structural encoder\\Encoder compression: $\mathbf q_s$};
\coordinate (t_merge_top) at (6.75,1.35);
\coordinate (t_merge_mid) at (6.75,0);
\coordinate (t_merge_bot) at (6.75,-1.35);
\draw[thick] (t_merge_top)--(t_merge_bot);
\node[fusion] (t_fusion) at (9.05,0) {Attention-guided\\multimodal fusion\\$\mathbf q_f$};
\node[output] (t_out) at (12.5,0) {Prediction head\\Sigmoid score\\$\hat y$};
\foreach \a/\b in {t_seq/t_seqenc,t_pssm/t_evoenc,t_contact/t_strenc}{\draw[arr] (\a.east)--(\b.west);}
\draw[arr] (t_seqenc.east)--(t_merge_top);
\draw[arr] (t_evoenc.east)--(t_merge_mid);
\draw[arr] (t_strenc.east)--(t_merge_bot);
\draw[arr] (t_merge_mid)--(t_fusion.west);
\draw[arr] (t_fusion.east)--(t_out.west);
\node[panel,fit=(t_seq)(t_pssm)(t_contact)(t_seqenc)(t_evoenc)(t_strenc)(t_fusion)(t_out),label={[font=\bfseries]below: Phase II: Target-domain adaptation (miRNA-associated resource)}] (targetpanel) {};
\end{scope}
\draw[->,thick,dashed] (sourcepanel.south)--node[right,align=left,font=\footnotesize]{Transfer pretrained parameters;\\fine-tune the same architecture}(targetpanel.north);
\end{tikzpicture}
\caption{YMiRNet architecture. Source pretraining and target adaptation use the same sequence, PSSM, and contact-map branches, attention-guided fusion, and sigmoid prediction head. Modality-specific projections are included within the fusion block, as defined in Section~\ref{sec:fusion}. The dashed arrow denotes transfer of pretrained parameters for target fine-tuning.}
\label{fig:model}
\end{figure*}

Let $(r,e_p,s_p,y)$ denote a labeled example containing an RNA/miRNA sequence, vectorized protein evolutionary and structural inputs, and a benchmark binary label. The model computes
\begin{equation}
\hat y=f_\theta(r,e_p,s_p),\qquad \hat y\in[0,1].
\end{equation}
Here $\theta$ includes the trainable encoders, modality projections, fusion parameters, and prediction head. The sigmoid output is a score fitted to the benchmark labels. Figure~\ref{fig:model} summarizes the architecture and its two training phases.

\subsection{Sequence Encoder and Attention}
The sequence branch maps each nucleotide to a 128-dimensional embedding, followed by a bidirectional LSTM with 128 hidden units in each direction. Let $\mathbf h_\ell$ denote the resulting state representation at biological nucleotide position $\ell$. Sequence attention aggregates the states as
\begin{equation}
\mathbf q_r=\sum_{\ell=1}^{L}\alpha_\ell\mathbf h_\ell,\qquad \alpha_\ell\geq0,\quad\sum_{\ell=1}^{L}\alpha_\ell=1.
\label{eq:seq}
\end{equation}
The index $\ell$ denotes nucleotide position, while $n$ indexes examples in the loss. The existing modality-specific projection maps $\mathbf q_r$ into the shared 128-dimensional fusion space. This notation leaves the directional-state merge convention unspecified; its implementation must be recorded for reproduction.

Bidirectional processing represents each position using context on both sides. Attention pooling then produces one fixed-length sequence representation while allowing positions to contribute unequally. This is a sequence-aggregation choice, whose optimality relative to simpler encoders is not tested here. Attention weights alone do not establish binding motifs or causal explanations~\cite{attention2019}.

\subsection{Protein Encoders}
The evolutionary and structural encoders map their vectorized inputs to compact representations:
\begin{equation}
\mathbf q_e=g_\phi(e_p)\in\R^{128},\qquad \mathbf q_s=h_\psi(s_p)\in\R^{128}.
\end{equation}
These fully connected compression encoders use nonlinear activation and dropout to produce compact protein representations. Their parameters are jointly optimized through the interaction-label loss. Only encoder blocks enter the classifier; no decoder or separate reconstruction objective is specified. Compression consequently serves supervised feature learning within the scoring model.

The 128-dimensional protein and fusion representations provide a common compact interface across modalities and retain the embedding scale used in the earlier resource. They are a design configuration, rather than a demonstrated optimum for YMiRNet. A latent-width sensitivity analysis and comparisons with simpler protein summaries remain necessary to establish the most efficient representation.

\subsection{Modality Projection and Fusion}
\label{sec:fusion}
The three representations need not have the same input dimension. Trainable projections map them into a shared 128-dimensional space:
\begin{equation}
\mathbf m_k=\tanh(\mathbf W_k\mathbf q_k+\mathbf b_k),\quad k\in\{r,e,s\}.
\end{equation}
Each $\mathbf W_k$ maps the corresponding encoder output to 128 dimensions. Shared attention parameters then produce one scalar score per projected modality:
\begin{equation}
\begin{aligned} a_k&=\mathbf v_f^{\top}\tanh(\mathbf W_f\mathbf m_k+\mathbf b_f),\\ \beta_k&=\frac{\exp(a_k)}{\sum_{j\in\{r,e,s\}}\exp(a_j)}. \end{aligned}
\end{equation}
The fused representation is
\begin{equation}
\mathbf q_f=\sum_{k\in\{r,e,s\}}\beta_k\mathbf m_k\in\R^{128}.
\end{equation}
This module learns a normalized weighting of the three feature representations. Its modality scores are computed separately before normalization; it is not explicit residue-to-nucleotide cross-attention. Although relative weights vary with the supplied example, they do not establish which residues physically contact which miRNA positions.

\subsection{Prediction Head and Objective}
The prediction head maps the fused representation through fully connected layers of widths 128 and 64, using ReLU activation and dropout, followed by a sigmoid output:
\begin{equation}
\hat y=\sigma(\mathbf w_o^\top\mathbf z+b_o),\qquad \mathbf z\in\R^{64}.
\end{equation}
For $N$ labeled examples, the specified objective is binary cross-entropy:
\begin{equation}
\mathcal L_{\mathrm{BCE}}=-\frac{1}{N}\sum_{n=1}^{N}\left[y_n\log\hat y_n+(1-y_n)\log(1-\hat y_n)\right].
\end{equation}
The same binary objective and prediction-head structure are used in both training phases. The source and target labels supply supervision for the complete scoring model, including the protein compression and fusion parameters.

\subsection{Pretraining and Adaptation}
Phase I trains the architecture on source RNA--RBP examples. Phase II initializes from the pretrained model and fine-tunes it on the miRNA-associated target examples. Joint optimization includes the sequence encoder, both protein encoders, modality projections, fusion module, and prediction head; the formulation specifies no frozen-branch schedule. The transfer control uses the same target scoring architecture without source pretraining.

This strategy tests whether source-domain initialization is useful in the inherited target setting. It does not isolate transfer of RNA-binding biology from transfer of entity-specific associations. That distinction requires entity-aware and cross-domain overlap controls.

\section{Experimental Design}
\label{sec:experiments}
\subsection{Reported Training Configuration}
Table~\ref{tab:config} collects the stated configuration. Adam optimizes binary cross-entropy~\cite{kingma2014adam}. Source training uses a learning rate of $10^{-3}$, batch size 128, and at most 50 epochs. Adaptation uses $10^{-4}$, batch size 64, and at most 30 epochs. The smaller adaptation rate is intended to limit abrupt changes to transferred weights; its optimality has not been established.

\begin{table}[t]
\caption{Stated YMiRNet configuration. Unspecified implementation details are discussed in Section~\ref{sec:repro}.}
\label{tab:config}
\centering\footnotesize
\begin{tabularx}{\columnwidth}{@{}YY@{}}
\toprule
Component & Configuration \\
\midrule
Nucleotide embedding & 128 dimensions \\
BiLSTM & 128 hidden units per direction \\
Protein representations / fusion space & 128 dimensions \\
Prediction head & Hidden widths 128 and 64; sigmoid output \\
Dropout & 0.2 in encoder/prediction layers \\
Optimizer and loss & Adam; binary cross-entropy \\
Source training & $10^{-3}$ learning rate; batch 128; up to 50 epochs \\
Target adaptation & $10^{-4}$ learning rate; batch 64; up to 30 epochs \\
Validation & Stratified 10\% of training examples \\
Early stopping & Validation loss; patience 5 epochs \\
\bottomrule
\end{tabularx}
\end{table}

Early stopping selects the checkpoint with the lowest validation loss, with a patience of 5. The test partition is excluded from training, validation, hyperparameter selection, and checkpoint selection under the stated protocol. All variants retain the reported optimization settings; changes to model input and fusion define the ablations. The example-based validation partition has the same entity-overlap limitations as the test design.

\subsection{Metrics and Evidence Boundaries}
Accuracy measures the fraction of correctly classified examples. Precision and recall summarize positive predictions and recovery of benchmark positives, and F1 is their harmonic mean. ROC-AUC evaluates discrimination across score thresholds. Threshold-dependent metrics describe the operating point used in the original evaluation; the exact threshold and aggregation implementation require confirmation from the evaluation records.

The results are descriptive point estimates. Repeated-seed outcomes and prediction-level records are unavailable, so standard deviations, confidence intervals, PR-AUC, and calibration measures are not estimated. ROC-AUC does not establish precision at a different deployment prevalence, and a sigmoid output is not independently calibrated evidence of physical binding. The ablation differences are interpreted within these boundaries.

\subsection{Within-Model Ablations}
Three comparisons examine distinct parts of the formulation. First, the transfer control trains the target architecture without source pretraining, testing the contribution of source initialization under the inherited target split. Second, the modality comparison evaluates the sequence alone, the sequence plus PSSM, the sequence plus the contact map, and all three inputs. It examines whether each protein representation supplies useful discrimination beyond the sequence branch. Third, the fusion comparison replaces attention weighting with concatenation while retaining the prediction-head design.

Each comparison uses the full model as its reference. The component controls do not constitute a search over all reasonable architectures: removing inputs or changing fusion can also change parameter counts and optimization behavior. Repeated training and matched-capacity controls are needed to separate these effects from the intended component contribution.

\subsection{Separate Historical RNA--RBP Benchmark}
DeepMiRBP additionally reports a 31-dataset RNA-binding benchmark drawn from the iDeepS setting~\cite{azizian2024deepmirbp,pan2018prediction}. It contains 248,000 binding and 992,000 background sites, with 24,000 training, 6,000 validation, and 10,000 test examples per dataset, as described in the journal description. This 1,240,000-example benchmark is separate from the 18,380,117-example source resource in Table~\ref{tab:data}.

YMiRNet's reported average ROC-AUC on the 31-dataset setting is 0.871. This is a separate RNA-binding-site result and is not a pooled ROC-AUC over the complete source resource. Per-dataset predictions, confirmed split identifiers, and training repetitions are unavailable here; the value is retained as contextual evidence for RNA-binding representation learning, without constructing a cross-system ranking.

\section{Results}
\label{sec:results}
\subsection{Reported Classification Performance}
Table~\ref{tab:results} presents YMiRNet's source and target point estimates without a cross-system ranking. The target test set contains 3,605 labeled examples, and these results apply to that inherited example-level evaluation.

\begin{table}[t]
\caption{YMiRNet test performance. Values are point estimates; the dash denotes an unavailable complete-source ROC-AUC.}
\label{tab:results}
\centering\footnotesize
\begin{tabular}{@{}lccccc@{}}
\toprule
Test setting & Acc. & Prec. & Rec. & F1 & ROC-AUC \\
\midrule
Source RNA--RBP & 0.837 & 0.815 & 0.855 & 0.835 & --- \\
miRNA-associated target & 0.862 & 0.851 & 0.885 & 0.868 & 0.879 \\
\bottomrule
\end{tabular}
\end{table}

Higher target than source point estimates should not be read as evidence that the target task is intrinsically easier: protein coverage, labels, examples, and sequence contexts differ between domains.

\subsection{Transfer, Modalities, and Fusion}
Table~\ref{tab:ablation} summarizes the target-domain ablations. With source pretraining, target ROC-AUC is 0.879, compared with 0.870 for target-only training. The corresponding accuracy and F1 differences are both 0.009. The common direction of these three metrics is consistent with useful source initialization in this evaluation. A benefit concentrated specifically among low-support entities has not been measured.

\begin{table}[t]
\caption{Reported target-domain ablations. The full model is the shared reference for all three comparisons; values are point estimates.}
\label{tab:ablation}
\centering\footnotesize
\begin{tabularx}{\columnwidth}{@{}Yccc@{}}
\toprule
Configuration & Acc. & F1 & ROC-AUC \\
\midrule
Full model: transfer, three modalities, attention fusion & 0.862 & 0.868 & 0.879 \\
\midrule
Target-only training (no source pretraining) & 0.853 & 0.859 & 0.870 \\
Sequence only & 0.848 & 0.854 & 0.864 \\
Sequence + PSSM & 0.856 & 0.862 & 0.873 \\
Sequence + contact map & 0.854 & 0.860 & 0.871 \\
Concatenation fusion & 0.858 & 0.864 & 0.875 \\
\bottomrule
\end{tabularx}
\end{table}

Relative to sequence-only scoring, adding PSSM features changes ROC-AUC from 0.864 to 0.873, while adding contact maps changes it to 0.871. The full three-input model reaches 0.879. The full model is 0.015 points above the sequence-only model in ROC-AUC. Adding the contact-map branch to sequence plus PSSM corresponds to a difference of 0.006, while adding PSSM to sequence plus contact map corresponds to 0.008. These are configuration-level contrasts; the reported ordering suggests complementary information but does not measure a causal or statistically independent contribution from either modality.

Attention fusion achieves an ROC-AUC of 0.879, compared with 0.875 for concatenation. Accuracy and F1 each differ by 0.004. The concatenation control retains substantial discrimination, so the observed difference should be weighed against variability and computational cost. Adaptive weighting remains an architectural option supported by this exploratory comparison, rather than an established requirement for effective scoring.

\section{Discussion and Limitations}
\label{sec:discussion}
\subsection{Interpreting the Multimodal Formulation}
The three inputs describe different aspects of an example. The nucleotide branch provides sequence context, the PSSM branch summarizes protein evolutionary preferences, and the contact-map branch describes intraprotein topology. Their common fusion space permits supervised weighting without requiring raw sequence positions and protein residues to have a one-to-one correspondence. The current mechanism assigns weights to entire modality representations; it does not learn an explicit nucleotide--residue contact matrix.

The biological motivation is concrete. YBX1-dependent sorting and YBX1 condensates connect protein-mediated recognition to the selective loading of miRNAs~\cite{shurtleff2016ybx1,liu2021selective}. A model that conditions on a specified protein offers one way to investigate such associations computationally. The present benchmark scores do not show that YMiRNet recovers those mechanisms, and the journal's biological case studies do not validate its learned representations.

A prospective combined workflow could use DeepMiRBP to generate candidates and a separately validated scoring model to assess supplied pairs. Such an evaluation should measure candidate recall, ranking quality, and classification. It should also record feature availability: a protein lacking a reliable evolutionary profile or structural representation falls outside the fully specified three-input setting. Experimental follow-up would remain the endpoint for validating a proposed interaction.

\subsection{Complexity and Practical Trade-offs}
Three input branches introduce feature-generation, storage, and model-maintenance costs. PSSM construction and protein-structure acquisition may dominate preprocessing, while dense processing of a vectorized $P\times P$ contact map scales quadratically in protein length at the input representation level. Protein-only computations can in principle be cached for a fixed trained model, but no cache-based timing experiment is reported.

Trainable parameter counts, hardware, memory consumption, training time, and per-pair inference latency are not reported. The unknown protein input widths and compression-layer sizes also prevent a defensible total parameter count. Predictive differences alone therefore do not establish that the added complexity is justified. Sequence-only and concatenation variants provide useful reference points for a future joint analysis of predictive quality, preprocessing burden, memory, and inference cost.

\subsection{Biological Interpretation and RNA Structure}
The model uses nucleotide sequence without an explicit RNA secondary-structure input. The same sequence can occur in a stem, loop, bulge, or multiloop and may exhibit different accessibility in each context. Sequence-only context learning does not demonstrate recovery of those structural states. This is a particular concern when transferring from longer source windows to short mature miRNAs or when precursor and mature miRNA contexts differ.

Future models could incorporate nucleotide pairing probabilities, accessibility, or experimentally informed structural annotations. Such additions should be evaluated using matched splits and feature availability controls. Protein contact maps describe intraprotein topology; they do not supply the missing RNA structure or an RNA--protein interface.

No nucleotide-attention maps, modality-weight distributions, perturbation tests, or experimental binding-site validations are reported. Assessing the biological meaning of learned features would require attribution stability, sequence perturbation, and independent annotations or binding experiments. Such analyses should distinguish RNA sequence patterns from protein-level or assay-specific shortcuts.

\subsection{Generalization, Label Quality, and Uncertainty}
Cold-protein, cold-miRNA, homology-controlled, and independent external tests remain absent. Entity overlap and correlated windows may inflate example-level performance compared with a deployment setting involving novel molecules. Source-to-target duplication is also an unresolved concern. Neither the dataset totals nor source pretraining establishes transfer to a previously unseen protein family.

Benchmark negatives are imperfect proxies for non-binding, and experimental resources may emphasize particular proteins or assays. Precision will depend on the prevalence and label quality of the deployment population. ROC-AUC, even when favorable, cannot establish calibrated confidence or expected success of wet-laboratory follow-up. Precision--recall analysis, reliability assessment, and appropriate uncertainty estimates require per-example scores and a clearly defined evaluation population.

Multiple training seeds would quantify the variability in optimization. Paired resampling for test uncertainty should account for shared entities and correlated examples; resampling examples alone would not measure training randomness. A low-support-entity analysis would directly test whether source initialization helps molecules with limited target supervision. These are separate evaluation questions and require different experimental records.

\subsection{Reproducibility Scope}
\label{sec:repro}
The formulation, stated training configuration, split totals, and aggregate results are described here, but exact end-to-end reproduction remains limited by missing data and implementation metadata. Necessary items include sequence-to-protein label manifests; accessions and split identifiers; overlap and homology statistics; target-negative rules; precise PSSM search database, release, iterations, thresholds, and normalization; structure/model/chain selection; protein tensor construction; and complete compression and sequence-attention layer specifications.

Reproduction also requires random seeds, software versions, threshold and metric-aggregation rules, model checkpoints, prediction-level outputs, and a resource profile. These details cannot be reconstructed from summary tables or substituted with plausible defaults. The missing evidence limits the strength of both the architectural attribution and any comparison with other methods.

\section{Conclusion}
YMiRNet combines RNA sequence, protein evolutionary profiles, and protein contact maps in a supervised scoring architecture that is pretrained on RNA--RBP data and adapted to a miRNA-associated target resource. Its target accuracy, F1, and ROC-AUC are 0.862, 0.868, and 0.879. The within-model results motivate further study of source initialization, complementary protein features, and adaptive fusion. This classification formulation complements DeepMiRBP's candidate-oriented workflow. Complete pair-label provenance, reproducible feature construction, repeated-run uncertainty, entity-disjoint testing, contemporary encoder comparisons, and biological validation are the next steps toward assessing practical use.

\bibliographystyle{IEEEtran}
\bibliography{sample}
\end{document}